\documentclass[%
 reprint,
 superscriptaddress,
 amsmath,amssymb,
 prc,
]{revtex4-2}

\usepackage{graphicx}
\usepackage{dcolumn}
\usepackage{bm}

\usepackage{xcolor}

\begin{document}

\preprint{APS/123-QED}

\title{Search for Invisible Decay Modes of Nuclear Excited States with BeEST}

%


\providecommand{\BeESTAffYale}{Wright Laboratory, Department of Physics, Yale University, New Haven, Connecticut 06520, USA}
\providecommand{\BeESTAffMines}{Department of Physics, Colorado School of Mines, Golden, Colorado 80401, USA}
\providecommand{\BeESTAffLLNL}{Lawrence Livermore National Laboratory, Livermore, California 94550, USA}
\providecommand{\BeESTAffTRIUMF}{TRIUMF, Vancouver, British Columbia V6T 2A3, Canada}
\providecommand{\BeESTAffNOVA}{LIBPhys, LA-REAL, NOVA FCT, Universidade NOVA de Lisboa, 2829-516 Caparica, Portugal}
\providecommand{\BeESTAffStrasbourg}{Universit{\'e} de Strasbourg, CNRS, Institut de Physique et Chimie des Mat{\'e}riaux de Strasbourg, UMR 7504, F-67000 Strasbourg, France}
\providecommand{\BeESTAffSTAR}{STAR Cryoelectronics LLC, Santa Fe, New Mexico 87508, USA}
\providecommand{\BeESTAffMinesSIF}{Shared Instrumentation Facility, Colorado School of Mines, Golden, Colorado 80401, USA}
\providecommand{\BeESTAffXIA}{XIA LLC, Oakland, California 94601, USA}
\providecommand{\BeESTAffCaen}{LPC Caen, ENSICAEN, Universit{\'e} de Caen, CNRS/IN2P3, 14000 Caen, France}
\providecommand{\BeESTAffMcMaster}{Department of Physics and Astronomy, McMaster University, Hamilton, Ontario L8S 4M1, Canada}
\providecommand{\BeESTAffCEA}{Universit{\'e} Paris-Saclay, CEA, List, Laboratoire National Henri Becquerel (LNE-LNHB), 91120 Palaiseau, France}
\providecommand{\BeESTAffPNNL}{Pacific Northwest National Laboratory, Richland, Washington 99354, USA}
\providecommand{\BeESTAffMI}{Arthur B. McDonald Canadian Astroparticle Physics Research Institute, Queen's University, Kingston, Ontario K7L 3N6, Canada}
\providecommand{\BeESTAffQueens}{Department of Physics, Engineering Physics and Astronomy, Queen's University, Kingston, Ontario K7L 3N6, Canada}

\author{Sierra Wilde}
\email[Contact author: ]{sierra.wilde@pnnl.gov}
\altaffiliation[Present address: ]{\BeESTAffPNNL}
\affiliation{\BeESTAffYale}

\author{Connor Bray}
\altaffiliation[Present affiliation: ]{
Facility for Rare Isotope Beams, Michigan State University, East Lansing, Michigan 48824, USA}
\affiliation{\BeESTAffMines}
\affiliation{\BeESTAffLLNL}

\author{Inwook Kim}
\affiliation{\BeESTAffLLNL}

\author{Andrew Marino}
\altaffiliation[Present address: ]{National Institute of Standards and Technology, Boulder, Colorado 80305, USA}
\affiliation{\BeESTAffMines}

\author{David C. Moore}
\affiliation{\BeESTAffYale}

\author{Leendert M. Hayen}
\affiliation{\BeESTAffCaen}

\author{Pedro Amaro}
\affiliation{\BeESTAffNOVA}

\author{Adrien Andoche}
\altaffiliation[Present address: ]{Universit{\'e} Paris-Saclay, CEA, List, Laboratoire National Henri Becquerel (LNE-LNHB), 91120 Palaiseau, France}
\affiliation{\BeESTAffStrasbourg}

\author{Vincent Bosquet}
\affiliation{\BeESTAffCaen}

\author{Robin Cantor}
\affiliation{\BeESTAffSTAR}

\author{David Diercks}
\affiliation{\BeESTAffMinesSIF}

\author{Spencer Fretwell}
\altaffiliation[Present address: ]{Colorado Shared Instrumentation in Nanofabrication and Characterization (COSINC), University of Colorado Boulder, Boulder, Colorado 80309, USA}
\affiliation{\BeESTAffMines}
\affiliation{\BeESTAffLLNL}

\author{Mauro Guerra}
\affiliation{\BeESTAffNOVA}

\author{Driss Guillet}
\affiliation{\BeESTAffCaen}

\author{Ad Hall}
\affiliation{\BeESTAffSTAR}

\author{Jackson T. Harris}
\affiliation{\BeESTAffXIA}

\author{Paul-Antoine Hervieux}
\affiliation{\BeESTAffStrasbourg}

\author{Calvin Hinkle}
\affiliation{\BeESTAffMines}

\author{Mohamad Kanafani}
\affiliation{\BeESTAffCaen}

\author{Geon-Bo Kim}
\affiliation{\BeESTAffLLNL}

\author{Annika Lennarz}
\affiliation{\BeESTAffTRIUMF}
\affiliation{\BeESTAffMcMaster}

\author{Vincenzo Lordi}
\affiliation{\BeESTAffLLNL}

\author{Jorge Machado}
\affiliation{\BeESTAffNOVA}

\author{David McKeen}
\affiliation{\BeESTAffTRIUMF}

\author{Xavier Mougeot}
\affiliation{\BeESTAffCEA}

\author{Francisco Ponce}
\affiliation{\BeESTAffPNNL}

\author{Kathryn Ream}
\affiliation{\BeESTAffYale}

\author{Chris Ruiz}
\affiliation{\BeESTAffTRIUMF}

\author{Amit Samanta}
\affiliation{\BeESTAffLLNL}

\author{Jos{\'e} Paulo Santos}
\affiliation{\BeESTAffNOVA}

\author{Joseph Smolsky}
\altaffiliation[Present address: ]{STAR Cryoelectronics LLC, Santa Fe, New Mexico 87508, USA}
\affiliation{\BeESTAffMines}

\author{Caitlyn Stone-Whitehead}
\affiliation{\BeESTAffMines}

\author{Joseph Templet}
\affiliation{\BeESTAffMines}

\author{William K. Warburton}
\affiliation{\BeESTAffXIA}

\author{Benjamin Waters}
\altaffiliation[Present address: ]{Maybell Quantum, Denver, Colorado 80221, USA}
\affiliation{\BeESTAffMines}

\author{Kyle G. Leach}
\email[Contact author: ]{kyle.leach@queensu.ca}
\affiliation{\BeESTAffMI}
\affiliation{\BeESTAffQueens}
\affiliation{\BeESTAffMines}
\affiliation{\BeESTAffTRIUMF}

\author{Stephan Friedrich}
\affiliation{\BeESTAffLLNL}

\collaboration{BeEST Collaboration}
\noaffiliation

\date{\today}

\begin{abstract}
We present a search for neutral, massive particles that may be emitted in a small fraction of nuclear de-excitations through an analysis of the nuclear recoil spectrum in data taken during Phase-III of the BeEST experiment. Such massive particles would impart a nuclear recoil momentum that differs from emission of a massless photon during the de-excitation of the 477.6~keV excited state of $^7$Li, which is populated by approximately 10\% of electron capture decays of $^7$Be in BeEST. Analysis of the nuclear recoil spectrum for these excited state decays in the BeEST data places an upper limit on the branching ratio for the decay of this state to a massive invisible particle as stringent as $< 1.0 \times 10^{-3}$ (90\% CL) at the most sensitive region near masses of 420~keV. These limits are also interpreted as constraints on couplings to nucleons for specific models that could produce emission of dark photons or axion-like particles. Projected sensitivities for these techniques using isotopes with delayed isomeric transitions that avoid the backgrounds present in BeEST are also presented, indicating that similar analyses with optimized isotopes may enable searches for such invisible particles at couplings beyond existing laboratory or astrophysical constraints.
\end{abstract}

\maketitle


\section{\label{sec:intro}Introduction}
Identifying the nature of dark matter remains an unresolved experimental challenge. A number of models for dark matter consider that relic particles could be part of a larger dark sector, containing new particles and interactions that have only small couplings to particles in the Standard Model (SM)~\cite{lanfranchi_search_2021}. While there are significant constraints on light, sub-MeV particles in such a dark sector that interact with electrons~\cite{knapen_light_2017}, there are much weaker constraints on the existence of such particles if they predominantly couple to nucleons, especially for masses $\gtrsim$ 100 keV where astrophysical constraints are relatively weak~\cite{green_cosmology_2017}. 

Detection of such particles in the laboratory poses a significant challenge due to their small couplings. However, precision measurements of nuclear decays may permit the identification of rare processes that lead to emission of a dark sector particle in a small fraction of decays. Previous work has considered searches for such particles using high-activity radioactive sources with well-characterized $\gamma$ cascades, where a ``missing'' $\gamma$ in the cascade could be used to identify that an otherwise invisible particle had been emitted~\cite{Minowa1993La139, benato_invisible_2019, dent_pathfinder_2022}. Due to the high statistics achievable with a high-activity source and long measurement times, extremely rare processes could be identified, provided backgrounds are sufficiently controlled. In practice, achieving the necessary background levels requires extremely high $\gamma$ detection efficiency to ensure that any missing $\gamma$ events arise from escape of a dark sector particle rather than interactions in inactive detector materials~\cite{dent_pathfinder_2022}. 

Here, we consider an alternative approach to search for such decays, which does not require high efficiency detection of all emitted $\gamma$-rays. Instead, the kinematics of nuclear recoils (NR) induced by nuclear decays in the Beryllium Electron capture in Superconducting Tunnel junctions (BeEST) experiment are reconstructed through precise measurements of the NR energy~\cite{leach_beest_2022, friedrich_limits_2021, kim_signal_2025}. Emission of a massive dark sector particle (rather than a massless $\gamma$) would lead to small distortions in the resulting energy spectrum of the NRs. Precision measurements of weak nuclear decays are among the most sensitive probes of beyond-the-SM (BSM) physics in the neutrino sector~\cite{brodeur_nuclear_nodate, hayen_beta_2026}. The methods used here build on techniques previously established by BeEST to search for invisible particles such as massive, sterile neutrinos emitted in weak nuclear decays, which have demonstrated world-leading sensitivity in the 100--850~keV mass range~\cite{friedrich_limits_2021}. Since these techniques rely on the decay kinematics alone, they can provide sensitivity to any invisible massive particles emitted even in a small fraction of decays, independent of the coupling~\cite{delima2026hadronicprobesnonstandardneutrino}. In this work, we demonstrate BeEST's potential to probe BSM physics beyond the neutrino sector by searching for massive, invisible particles that could be emitted during nuclear de-excitations following weak decays. In addition to this proof-of-principle search, we provide estimates of the sensitivity that may be possible using related techniques to search for a variety of candidates for new BSM particles using optimized isotopes and detector configurations.

\section{\label{sec:level2}Experimental Description}
The BeEST experiment was designed to precisely measure the energy spectrum of electron capture (EC) decays of $^7$Be to search for sterile neutrinos~\cite{leach_beest_2022}. $^7$Be is implanted directly in an array of superconducting tunnel junctions (STJs), which measure the energy of the NR of the $^7$Li daughter and any energy deposited by atomic de-excitations following the decay. For sterile neutrino searches, the resulting NR spectrum can be used to infer the momentum of the neutrino emitted in each decay, allowing decays in which the neutrino momentum is inconsistent with the SM to be detected.

In Phases I and II, the BeEST experiment demonstrated that STJs were capable of NR measurements of $^7$Be EC and performed the first searches for sub-MeV sterile neutrinos with this technique~\cite{leach_beest_2022}. Currently, these results provide the most sensitive constraints to date on sterile neutrinos in the mass range of $100-850$ keV~\cite{friedrich_limits_2021}. Phase-III of the experiment increased the total decay statistics by nearly 100$\times$ by scaling the detector to a 36-pixel array of Ta STJs. A detailed description of the Phase-III detector and the experimental data taking and signal processing can be found in~\cite{kim_signal_2025}. 

\subsection{\label{sec:data_taking} Data acquisition, reconstruction, and selection cuts}
Data during Phase-III operations were collected over 50 days from 11/03/2022 to 12/28/2022 at Lawrence Livermore National Laboratory (LLNL). Two datasets were released to develop and test the signal processing and analysis pipeline. Dataset 1 was acquired on 11/06/2022 and Dataset 2 on 11/28/2022 \cite{kim_signal_2025}. These data correspond to two cycles of the adiabatic demagnetization refrigerator (ADR) used to cool the detector below 150~mK, corresponding to a total live time of approximately 43 hours. Data from these two cycles were chosen to remain unblinded in the sterile neutrino analysis and are used here to search for massive particle emission without loss of blindness for the primary analysis. The analysis presented here is not a blind analysis, although all data selection, cuts, and the analysis procedure were determined prior to performing fits to the signal model to minimize potential biases. Approximately $1.3 \times 10^7$ events are selected in this data period for the analysis below. 

The data reconstruction follows procedures identical to those developed for the sterile neutrino search~\cite{kim_signal_2025}. Briefly, data on each channel are continuously digitized during data taking, and pulses are reconstructed using trapezoidal filtering. A pulsed ultraviolet (UV) laser is triggered to produce events throughout the data acquisition period, having a discrete number of 3.49865(15)~eV photons incident on each pixel. This laser calibration is used to calibrate the energy scale to sub-percent accuracy~\cite{kim_signal_2025}. The energy spectrum for events depositing energy in a single channel is reconstructed from these calibrated pulse energies, after applying cuts to remove pileup and noise pickup events~\cite{kim_signal_2025}.

\begin{figure}[t]
    \centering
    \includegraphics[width=\columnwidth]{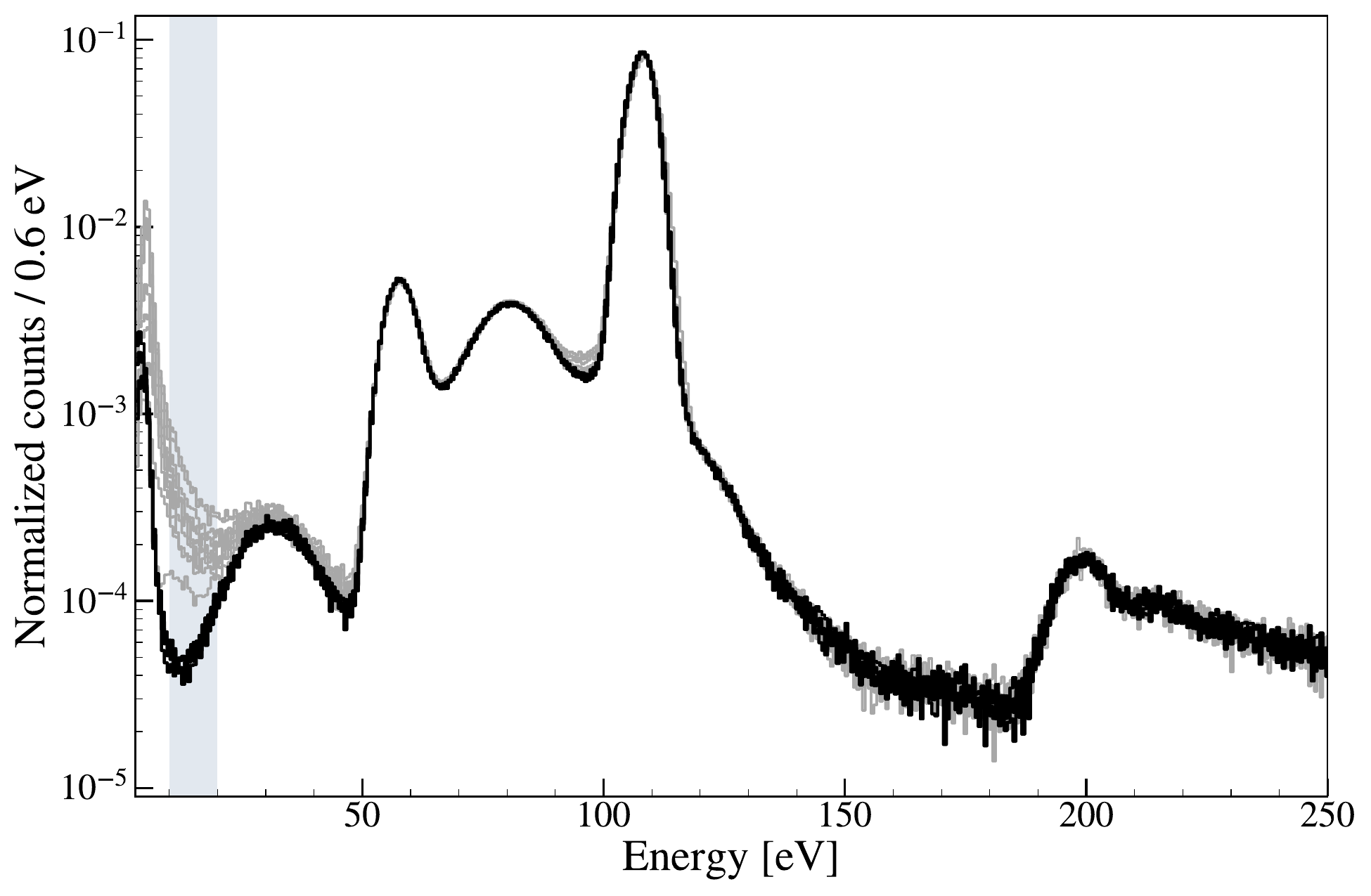}
    \caption{Energy spectra for the channels used in this analysis (black) and the higher background channels that are excluded (gray), normalized to the counts in the KGS peak in each channel. The channel selection was based on the background rate in the 10--20~eV region, to remove channels that would degrade the sensitivity to small spectral distortions in this region due to their higher backgrounds. The shaded band indicates the 10--20~eV region used for the channel selection.}
    \label{fig:channelplot}
\end{figure}

For the analysis considered here, relevant spectral distortions for identifying a potential signal may appear at lower energies (between 10--20~eV) than in the primary BeEST sterile neutrino analysis, which imposes an analysis energy threshold of 20~eV~\cite{kim_signal_2025}. However, a background peak present on all channels appears at lower energy (centered around $3.5$~eV), whose tail extends into the 10--20~eV region. Previous studies of this background peak indicate that it arises from delayed relaxation of metastable states in the surface oxide of the detector excited by energetic electrons from a previous decay~\cite{kim_signal_2025}. There is also significant channel-to-channel variation in this peak and in its high energy tail. The variation in the tail above 10~eV, where the detection efficiency is near unity, is consistent with differences in the implantation profile near the pixel edges caused by imperfect alignment of the Si mask during implantation. The relative amplitude of the 3.5~eV peak also varies between channels, which may arise from differences in the surface oxide between channels or from variations in the reconstruction efficiency near threshold~\cite{kim_signal_2025}.
To avoid degradation in the analysis sensitivity due to these high background channels, data were selected only from channels with the lowest measured backgrounds in the 10--20~eV region. As shown in Fig.~\ref{fig:channelplot}, a cluster of lower background channels is observed, which are well separated in their average rate from the remaining channels showing an elevated background rate in this region.  
From the 16 channels that are used in the primary sterile neutrino analysis, channels 0, 1, 6, and 10 from Datasets 1 and 2 and channel 12 from Dataset 1 were selected to perform the analysis described here. The channels selected for the analysis here have background levels in the 10--20~eV region ranging from 0.09\% to 0.10\% relative to the counts in the KGS peak. The rejected channels have backgrounds ranging from 0.20\% to 0.76\%. Therefore a cut removing channels with normalized backgrounds in this region $>0.15$\% of the KGS peak counts cleanly removes the high background channels while preserving the 5 channels that have a lower, consistent background level in this region.

Data were combined across all selected channels to produce a summed spectrum between the lower analysis threshold of 3~eV, and the 
upper energy threshold of 250~eV~\cite{kim_signal_2025}. 
Events remain well-reconstructed and calibrated in the range from 6--250~eV, with the trigger efficiency exceeding 99\% for all selected channels above 6~eV, based on studies of the reconstruction of injected pulses with noise sampled from the data taking period~\cite{kim_signal_2025}. Between 3--6~eV, there is a channel dependent decrease in the reconstruction efficiency. However, this region is included in the analysis only to model the high-energy tail of the background peak centered at 3.5~eV, and $<0.5\%$ of the simulated signal lies below 6~eV at all masses considered, so a correction for this non-unity efficiency is not required for this analysis. Laser calibration data are also available to ensure calibration of the energy scale in the low energy region above 7~eV (corresponding to two laser photons). Fitting the laser peaks in the 7--20~eV region indicates that the energy scale in this region is precise to $<0.2\%$.

\subsection{\label{sec:invisible}Invisible particle emission during nuclear de-excitations in BeEST}
In this work, we focus on a proof-of-principle search for the emission of massive, BSM particles during de-excitations of the excited state of the $^7$Li daughter. While not the primary design target of BeEST, the decay spectrum acquired by the experiment can also be used to study rare processes that may occur during approximately 10\% of the decays in which the $^7$Be EC decay populates a short-lived excited state of $^7$Li. This state typically de-excites via $\gamma$ emission through a magnetic dipole (M1) transition to the ground state of the $^7$Li daughter~\cite{tilley_energy_2002}. A small E2 multipole component is also possible for this $\gamma$ transition, but the measured E2/M1 mixing ratio of $0.20(20)$~\cite{tilley_energy_2002} is consistent with zero, and even if present this component is sufficiently weak~\cite{lichtenstadt_low_1983} that it can be neglected for this analysis.


Ref.~\cite{dent_pathfinder_2022} considers the types of couplings to dark sector particles that may be observable from identifying rare de-excitation mechanisms in such transitions. Based on angular momentum and parity selection rules, a scalar particle can only be emitted in an electric multipole transition, while the axion-like particle--nucleon coupling requires magnetic transitions. The primarily M1 nature of the transition in $^{7}$Li is most optimized for searching for axion-like particles (ALPs) that couple to nucleons or for dark photons.
If the de-excitation occurs through emission of a massive particle such as an ALP or a dark photon, rather than the emission of a massless photon, the resulting NR energy will be suppressed. A rare decay component with such a suppressed NR energy will result in subtle perturbations to the expected spectral shape, which we analyze here. Following~\cite{dent_pathfinder_2022}, for the dark photon case we assume the emitted particle escapes the sensor without decaying to detectable particles such as electrons.

\subsection{\label{sec:spectralmodel}Spectral Model}
The observed spectrum in BeEST arising from the decay of $^7$Be has been modeled in detail by the collaboration in previous work~\cite{kim_signal_2025}. The BeEST data exhibits four main peaks in the energy spectrum, each corresponding to one of the primary paths through which the decay can proceed. These peaks correspond to the total deposited energy in the sensor by the NR and any atomic de-excitations (Auger electrons or x-rays) for decays from capture of a K-shell electron to the ground and excited states of $^7$Li (KGS and KES, respectively), as well as analogous peaks from capture of L-shell electrons to the ground or excited state (LGS and LES). 

The spectral model developed by BeEST to account for the background spectrum in the sterile neutrino search contains $\sim$40 parameters that describe the nuclear, atomic, and solid state effects on the decay spectrum~\cite{kim_signal_2025}. These parameters enable the model to account for the observed energy resolution and positions of the four primary spectral peaks, and include expected spectral contributions such as electron escape from the sensor film, shake up and shake off processes, pile-up, and substrate events~\cite{kim_signal_2025}. We adopt this same background model for the search presented here, with minor modifications to the fitting procedure to constrain the ES peak locations as described in Sec.~\ref{sec:shift_main}. We use the parameterized model for the shake up and shake off processes adopted in~\cite{kim_signal_2025}. A more recent theoretical analysis of these spectral components~\cite{guerra_shakeup_2026} is not included for this search, although any systematic mis-modeling of these (or other) components in the fit is incorporated through the signal recovery systematic evaluated in Sec.~\ref{sec:analysis}.

In addition to the background model, we model the expected spectral distortions that would be present in the case of massive particle emission during de-excitations of the $^7$Li$^*$ daughter.
This signal model primarily perturbs the spectral shape near the excited state (ES) peaks. In the following sections, we discuss the spectral modeling of these perturbations and their incorporation into the fitting model.

\subsubsection{\label{sec:kinematics} Decay kinematics for massive particle emission}
$^7$Be decays via electron capture to the first excited state of its daughter, $^7$Li$^*$, with a branching ratio of 10.44(4)\%~\cite{tilley_energy_2002}. This state is short-lived, with a $T_{1/2} = 72.8(20)$ fs half-life~\cite{tilley_energy_2002}. When the nucleus de-excites through emission of a 477.603(2)~keV $\gamma$~\cite{helmer_recommended_2000}, the $^7$Li$^*$ nucleus is still in motion from the recoil produced from the initial decay and carries non-zero momentum. The $\gamma$ emitted during this subsequent de-excitation then produces a second nuclear recoil that can either increase or decrease this momentum, depending on the direction of the emitted $\gamma$ relative to the $^7$Li recoil at the time of its de-excitation. The angular dependence of the recoil kinematics results in a broadening in energy of the ES peaks compared to the GS decays. The energy deposited by the atomic de-excitations is identical for electron captures regardless of whether they occur through the GS or ES of the $^7$Li daughter. Since the initial NR from the neutrino emission is monoenergetic in either case, the ES peaks are modeled by convolving the best-fit line shape for the corresponding GS decay peak with a kernel describing the kinematic broadening due to the additional NR and by shifting this peak by the measured GS--ES offset (see Sec.~\ref{sec:shift_main}). This kernel will differ for emission of a massless $\gamma$ or massive particle due to the reduced momentum of the emitted particle, leading to the spectral distortions of interest for the searches performed here.

\begin{figure*}[t]
    \centering
    \includegraphics[width=\textwidth]{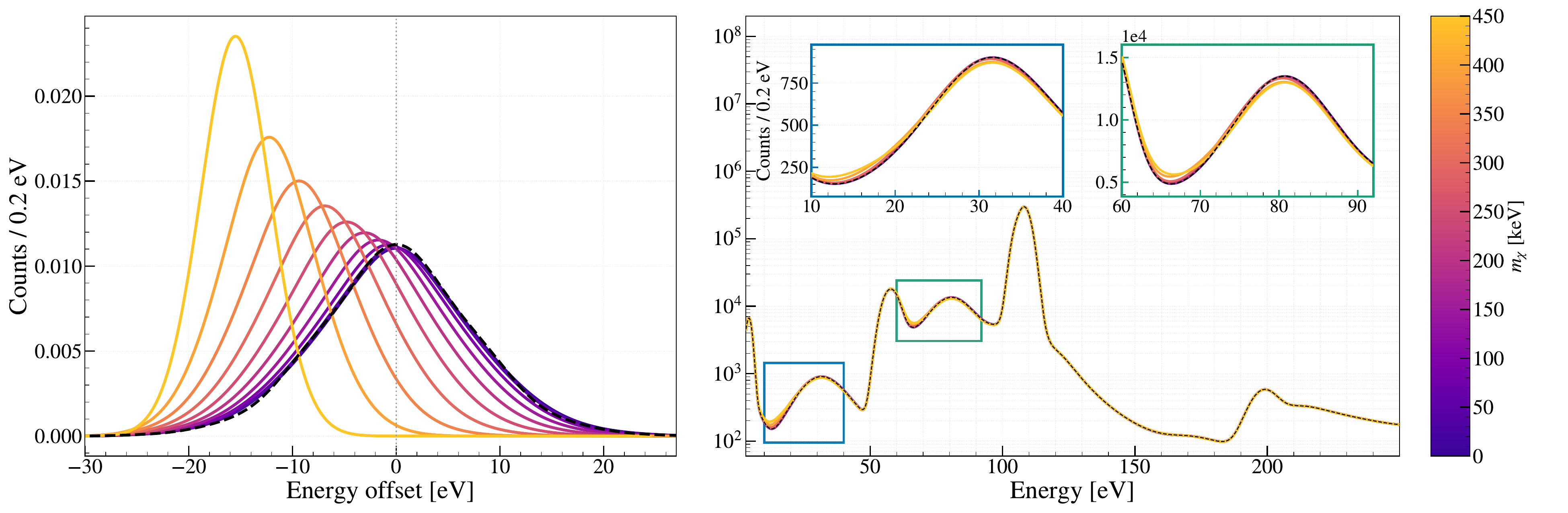}
    \caption{(left) Broadening kernels at various invisible particle masses. Lighter colors represent emitted particles with higher masses and darker colors represent particles with lower masses, as indicated by the color bar on the right. The black dashed curve is the broadening kernel for $\gamma$ emission~\cite{bray_high-precision_2024, bray_phase-iii_2026}. As mass increases, the kernel deviates from the case for $\gamma$ emission and shifts to lower energy while its peak narrows. (right) Model for the BeEST spectrum with injected signals from a range of invisible particle masses, with a branching ratio $\mathrm{BR_{inv}} = 0.04$. The branching ratio is $\sim 10$ times higher than the sensitivity to emphasize the spectral differences in the presence of massive particle emission. The signal predominantly affects the KES and LES peaks, shown in the green and blue insets, respectively.}
    \label{fig:kernelsandes}
\end{figure*}

For this work, the kernel used to describe broadening for de-excitations in which a $\gamma$ is emitted is based on Ref.~\cite{bray_high-precision_2024, bray_phase-iii_2026}. This work precisely measured the lineshape for ES decays without contamination from the more numerous GS decays in the BeEST data by selecting coincidences between $^7$Be decay events in BeEST's STJs and the simultaneous detection of a $\gamma$ in an external NaI(Tl) scintillation detector. The kernel that describes the broadening of the measured $\gamma$-tagged ES lineshape was deconvolved from this coincidence spectrum using the GS peak shapes. Analysis of the detailed shape of this broadening kernel permits the extraction of the average energy loss of the $^7$Li daughter as a function of time as it travels within the Ta STJ following the initial recoil~\cite{bray_high-precision_2024, bray_phase-iii_2026}. Since the kernel is reconstructed only for $\gamma$-tagged events, it is free from any contribution from invisible decay modes, if present.

The analysis above also allows us to calculate the broadening kernel expected for de-excitations that could occur through emission of a massive particle. For the massive particle case, a Monte Carlo (MC) simulation of the kinematics of the decay was performed using the average $^7$Li energy loss function from~\cite{bray_high-precision_2024, bray_phase-iii_2026}. For each simulated decay, a decay time is sampled from an exponential distribution using the $^7$Li excited state half-life. The average energy already deposited by the primary nuclear recoil at the decay time is then recorded, along with the remaining momentum. A random emission angle, $\theta$, is then sampled isotropically in the rest frame of the recoiling nucleus at the decay time. Since the $^7$Li$^*$ has typical speed $\lesssim 10^{-4} c$ at the decay time, relativistic effects can be neglected. 
The momentum imparted by the second particle emission, $|p| = \sqrt{E_\gamma^2 - m_\chi^2}$, in the direction $\theta$ relative to the nuclear recoil, is then added to the momentum of the nucleus and its total remaining momentum is converted back to energy. Here $E_\gamma$ is the energy of the particle emitted during the de-excitation of $^7$Li$^*$ (equal to the known emitted $\gamma$ energy from this state), and $m_\chi$ is the mass of the emitted particle. This form assumes the de-excitation occurs through emission of a single massive particle, resulting in the kinematics for a two-body decay. This final deposited energy is summed with the energy deposited prior to the excited state decay and convolved with a Gaussian representing broadening not modeled in the simulation. Since the simulation includes only the average energy loss of the recoiling $^7$Li$^*$, event-by-event fluctuations in the loss are not simulated. The width of this Gaussian is determined by matching the simulated width to the kernel deconvolved from the ES peak in the $\gamma$-tagged data~\cite{bray_high-precision_2024, bray_phase-iii_2026}. Figure~\ref{fig:kernelsandes} (left) shows the kernels calculated for several different $m_{\chi}$, showing both the expected larger energy offset and narrowing with increasing particle mass. As the mass approaches zero, the kernel reaches the maximum possible spread and matches that determined for the $\gamma$ tagged data. The emission of a massless invisible particle would be indistinguishable from the SM $\gamma$, since they would impart the same momentum to the recoiling nucleus.


\subsubsection{\label{sec:speccontribution} Signal component}

 The BeEST background model is augmented to include a possible signal component arising from massive particle emission by convolving a portion of the ES peaks with the broadening kernel described in Sec.~\ref{sec:kinematics}. The weighting of this massive particle emission component relative to the component due to $\gamma$ emission is parameterized by a single parameter, $\mathrm{BR_{inv}}$, denoting the branching ratio to an invisible decay mode. The mixture of the two components is modeled as $(1-\mathrm{BR_{inv}})K_\gamma + \mathrm{BR_{inv}}K_\chi$, where $K_\gamma$ and $K_\chi$ are the kernels for $\gamma$ and massive particle emission respectively, which preserves the total number of ES events as $\mathrm{BR_{inv}}$ varies. Figure~\ref{fig:kernelsandes} (right) shows the expected NR spectrum with $\mathrm{BR_{inv}} = 0.04$ for several particle masses between 0 and 450~keV, compared to the background-only model. The search will be the most sensitive in the lower parts of the ES peaks, where the massive particle emission shifts these peaks to lower energies.

\subsubsection{\label{sec:shift_main}Constraint on ES peak locations}
In prior BeEST analyses, the background model contained a free parameter describing the energy shift from the GS peaks to the ES peaks, which was constrained by the peak locations in the data itself. However, for this analysis this energy difference is degenerate with a possible signal, since massive particle emission would cause the ES peaks to widen and shift slightly downward. If unconstrained, this parameter can absorb any true signal by increasing its value. Alternatively, if the energy difference is too low, it could bias the fits in favor of finding a larger signal than what is truly present.

To avoid the degeneracies described above, we measured the energy difference between the GS and ES peaks using $\gamma$-tagged coincidence data from~\cite{bray_high-precision_2024, bray_phase-iii_2026}. This provided an independent measure of the location of the ES peak that does not rely on the spectrum used to search for a massive particle signal. By tagging a $\gamma$ in coincidence with observing the ES nuclear recoil peak, the location of the KES peak when massive particle emission is not present could be determined unambiguously. 
To determine the peak shift, the dataset with $\gamma$ tagging available was used. The KGS peak data were selected from this dataset from all events without requiring a detected $\gamma$ in coincidence, while the KES peak data were selected from the tagged coincidence events. The peaks in each selected event set were fit with a Gaussian and a Gaussian convolved with the $\gamma$ kernel, respectively, to find their mean positions. The measured energy difference between the two peaks was $26.9 \pm 0.4$ eV, dominated by the 0.4~eV systematic shift observed in the same dataset between the untagged and tagged ES peaks. This observed shift was conservatively included as a systematic error on the peak location, implemented through a Gaussian constraint on the shift parameter in the likelihood analysis described in Sec.~\ref{sec:analysis}.

\subsubsection{Low energy background peak}
As described in Sec.~\ref{sec:data_taking}, the analysis threshold for the search considered here was lowered to 3~eV compared to the 20~eV threshold used in previous BeEST analyses~\cite{friedrich_limits_2021}, to include the spectral region below the LES peak in which a signal component from massive particle emission during the $^7$Li$^*$ de-excitation may be present. This region contains an additional background peak centered around 3.5~eV that was studied in detail in~\cite{kim_signal_2025}, which must be included in the background model for the analysis performed here. In contrast, the sterile neutrino search has negligible signal expected in this energy region, and it is accordingly excluded from those prior analyses~\cite{kim_signal_2025}.
To account for this background peak, a Gaussian peak and power law tail are additionally added to the fit model. The parameters of these components are constrained by the data in the upper half of the peak and its tail, which lie above the 3~eV threshold but below the lower edge of the LES peak where a signal component is expected.

\subsection{\label{sec:analysis} Fitting procedure}
To search for a potential signal component in the measured spectrum, we performed a binned profile likelihood analysis~\cite{Cowan:2010js}. For each invisible particle mass, the signal amplitude was scanned and the nuisance parameters needed to describe the background model were found that minimize the negative log likelihood (NLL) at that signal level. The primary technical challenge for this analysis is that the likelihood space is highly degenerate when including the large number of model parameters required to adequately describe the spectrum, resulting in several local minima with nearly equal NLL values, but with different sets of background parameters. These degeneracies can allow the fit to jump between local minima as the signal strength is profiled, since several parameters are only constrained by the data in combination with other degenerate parameters.

To mitigate this issue, the data were first fit to the background-only model at many different starting parameters to explore the landscape of local minima and identify the global minimum for the fit in the absence of a signal. From the results of this background fit, the nuisance parameters that contributed the most to the parameter degeneracies and that had little to no effect on the background fit or the signal search were identified and set to fixed values. For these conditioning studies, fixing up to seven of the most degenerate parameters was investigated, although it was found that fixing only the three most unconstrained parameters (and placing a Gaussian constraint on the ES peak location from independent measurements, as described in Sec.~\ref{sec:shift_main}), was sufficient to produce a stable profile at all particle masses. 

To ensure that fixing these degenerate parameters did not impact the constraints on a possible signal component, a dedicated sensitivity analysis was performed using an Asimov dataset~\cite{Cowan:2010js} constructed from the best-fit background model. For each set of fixed parameters, profiles were calculated with the degenerate parameters fixed at values corresponding to each of the local minima identified with NLL values within $2$ units of the NLL value identified as the global minimum. The resulting 90\% confidence level (CL) upper limit on $\mathrm{BR_{inv}}$ was compared for parameters fixed in each of these minima for the background-only Asimov dataset. While the data themselves do not fully constrain these nuisance parameters, this analysis finds that the resulting limit from the background-only Asimov dataset is consistent on average within 4\% for fixing the degenerate parameters in local minima whose NLL values were within 0.5 of the lowest NLL found for each mass. This analysis was repeated for nine masses throughout the search range, with consistent findings. This sensitivity study indicates that the constraints on a signal component from massive particle emission are expected to be independent of the specific set of degenerate background parameters chosen, as long as the parameters described the data reasonably well under the background-only hypothesis. Since the signal is expected to be at most a small perturbation to the background only spectrum (i.e., prior constraints indicate that $\mathrm{BR_{inv}}\ll 1$), this procedure ensures these unconstrained degenerate parameters do not jump to a region where the fit would misidentify a large signal component (as observed in background-only toy studies where the degenerate components are not constrained).


Finally, we performed systematic studies to constrain the impact of small residual errors that remained between the best fit model and the measured data set. Such fitting model errors could provide a systematic bias in the reconstruction of a potential signal component if its spectral shape were to overlap with model imperfections. This potential signal recovery error was determined using toy datasets that were drawn from a model that was skewed by the observed data/fit residuals. These toy datasets were then fit with the same procedure as used for the standard analysis. A signal was injected into these toy datasets in addition to the best fit background model at the upper limit at each mass determined in sensitivity studies with toy data. The difference between the true signal that was injected and the reconstructed signal in the median data set was then determined at each signal mass. This mass dependent error was added to the model as an additional nuisance parameter multiplying the signal strength, constrained by a Gaussian constraint with a relative error ranging from $10-40\%$ over the search range based on these studies.

Systematic studies were also performed to quantify the effect of mismodeling the stopping of the $^7$Li$^*$ recoil following the EC decay, which is a key input to constructing the signal model in this analysis. The stopping function was varied over its uncertainty determined from~\cite{bray_high-precision_2024, bray_phase-iii_2026}. The overall energy shift is unchanged by variations in this model, and the width of the broadening kernel varies by $<$2\% over the mass range considered in this analysis, as the stopping function and excited state half-life are varied within errors. This variation is subdominant to the signal recovery systematic arising from the background model errors described above.

\begin{figure}[t!]
    \centering
    \includegraphics[width=\columnwidth]{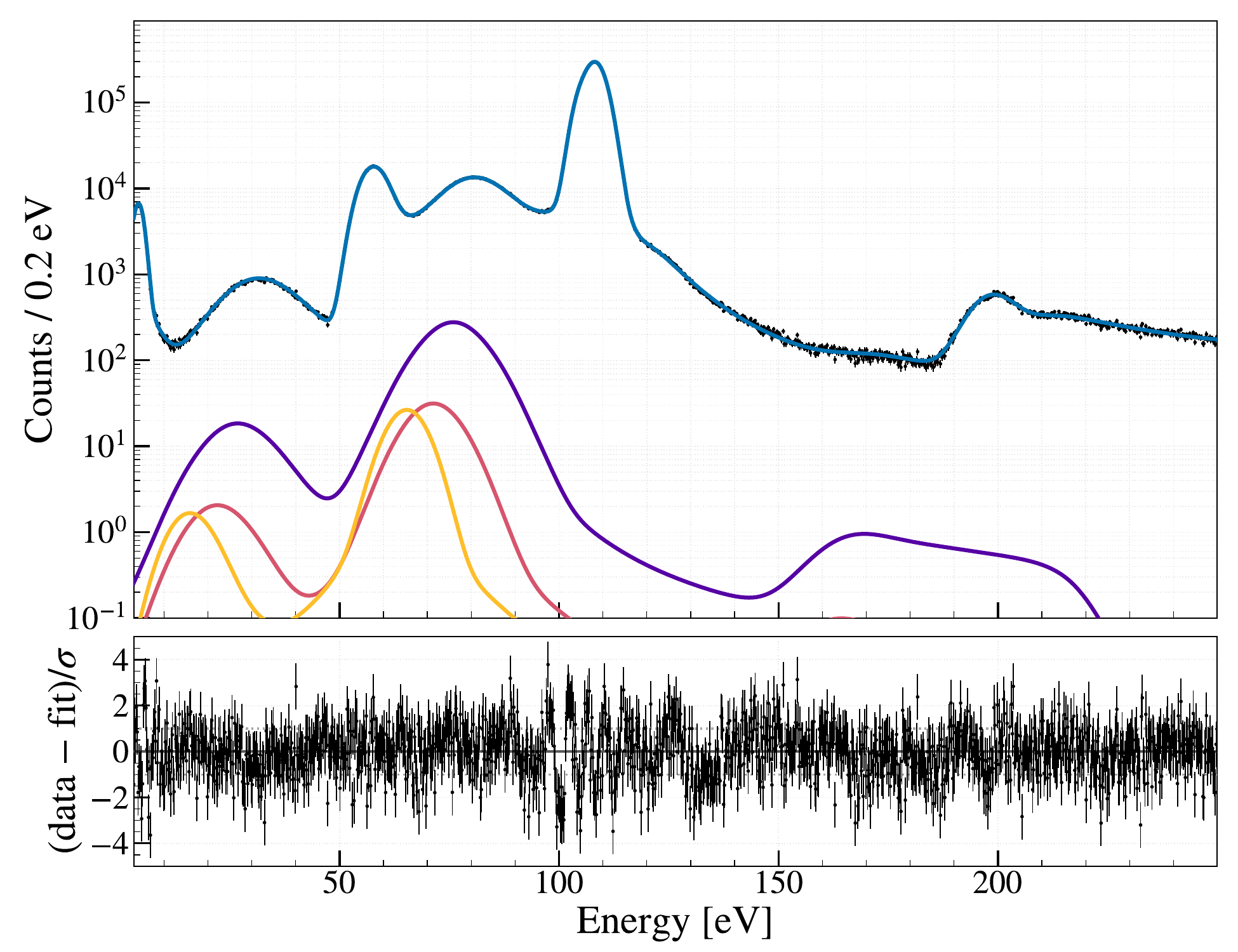}
    \caption{Best fit background-only model (blue) to the observed data (black points). Shown separately are the signal components corresponding to massive particle emission from the ES state at the 90\% CL upper limit for 3 example masses: 250~keV (purple), 350~keV (red), and 450~keV (yellow). The lower panel shows the residuals between the data and background-only fit normalized to the statistical errors, where $\sigma$ is the square root of the counts in each bin.}
    \label{fig:fit_results}
\end{figure}

\section{\label{sec:results}Results}

\begin{figure}[t!]
    \centering
    \includegraphics[width=\columnwidth]{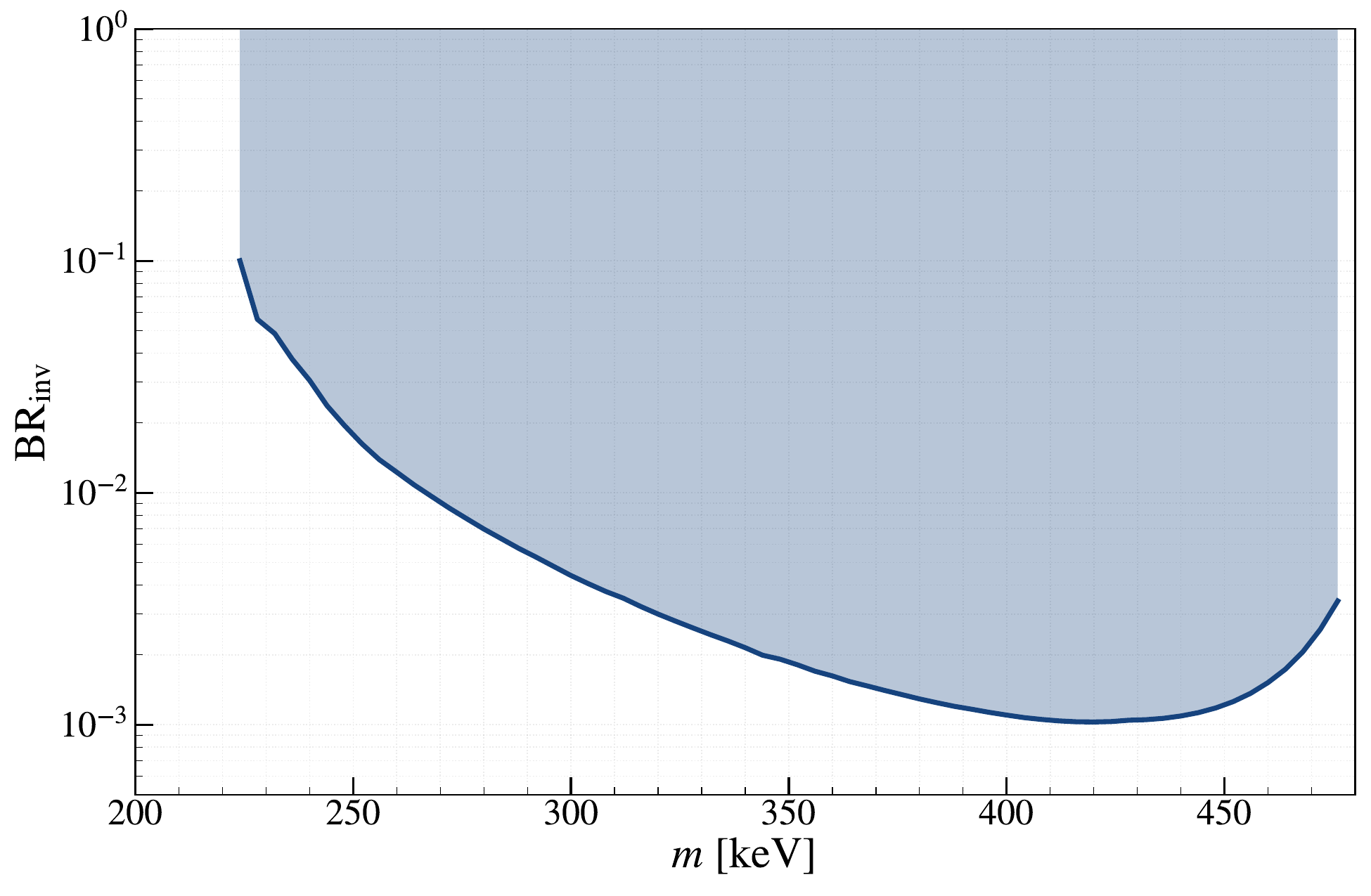}
    \caption{$90\%$ CL upper limit on the branching ratio for invisible decay modes of the 477.6~keV excited state of $^7$Li, $\mathrm{BR_{inv}}$, as a function of the emitted particle mass. Since the recoil spectrum depends on the emitted particle only through the kinematic shift of the recoil peaks, this limit is independent of the interaction model for a two body decay. The corresponding model-dependent constraints on specific particle couplings are shown in Fig.~\ref{fig:statreach}.}
    \label{fig:brlimit}
\end{figure}

The binned profile likelihood analysis described in the previous section was performed for masses between $0-476$~keV in steps of 4~keV using the subset of the BeEST Phase-III dataset described in Sec.~\ref{sec:data_taking}. Throughout the mass range considered, there is no evidence for a signal component, with the profile minimum consistent with zero signal strength. Figure~\ref{fig:fit_results} shows the best fit background-only model compared to the data, together with the signal at the 90\% CL upper limit for several example masses. The 90\% CL upper limit is then determined from the branching ratio at which the difference in the NLL from its minimum, $\Delta$NLL, reaches 1.35, assuming Wilks' theorem~\cite{wilks_1938, Cowan:2010js}. Figure~\ref{fig:brlimit} shows the resulting limit on the branching ratio for invisible decays, $\mathrm{BR}_{\mathrm{inv}}$, as a function of the emitted particle mass. 
In the mass range of $220 - 476$~keV, the likelihood analysis places an upper limit on the branching ratio to emission of a massive invisible particle. At smaller masses the analysis sensitivity is not sufficient to place a limit since the expected signal shape becomes indistinguishable from $\gamma$ emission. The strongest limit is reached in the region near $m = 420$~keV, where $\mathrm{BR}_{\mathrm{inv}} < 1.0\times10^{-3}$.

\section{\label{sec:opt_iso} Optimized isotopes for future work}
While these results demonstrate that the BeEST experiment can already search for invisible decay modes of excited state decays, $^{7}$Be was selected for its sensitivity to sterile neutrinos rather than its sensitivity to the models considered here. Extending the same techniques to isotopes specifically selected for these invisible decay modes can substantially enhance the sensitivity possible in future searches. 

In particular, isotopes that decay through a delayed isomeric transition, whose subsequent decay can be separated in time from the prompt decay of the feeding isotope, are especially of interest for searches targeted at these models. For such isotopes, any charged particles produced in the initial weak decay exit the sensor and the daughter nucleus comes to rest before the isomer decays, so that the nuclear recoil from the de-excitation appears as a sharp, isolated peak with no other significant energy deposits. The emission of a massive particle $\chi$ in place of the $\gamma$ would instead produce a peak shifted to lower energy by $\Delta E = m_\chi^2/2M$ for a small fraction of events, where $M$ is the mass of the daughter nucleus. In contrast to the search described above using $^7$Be decays, in which the signal appears as a subtle distortion of the excited state peaks, such isotopes allow for a search for a well-separated peak in a region of the recoil spectrum that potentially has much lower backgrounds.

To identify potential isomeric transitions of interest for these searches, the NuDat 3.0 database~\cite{noauthor_nudat_nodate} was searched to identify example isotopes that are suited for each of the couplings considered here. Following~\cite{dent_pathfinder_2022}, we consider isotopes optimized for scalar, pseudoscalar (e.g., ALPs), and vector couplings (e.g., dark photons) to nucleons.
As noted in Sec.~\ref{sec:invisible}, a scalar particle can only be emitted in an electric multipole transition, while the ALP--nucleon coupling requires magnetic transitions. Since the dark photon shares selection rules with the photon, the relative sensitivity for dark photons is typically independent of the multipole. High-multipolarity transitions are often of interest for these isotopes since we prefer long-lived isomeric states to mitigate backgrounds. Since the nuclear matrix element (NME) for both the $\gamma$ emission and massive-particle emission de-excitation paths is expected to be common for a given multipole, the NME cancels in the ratio of rates~\cite{donnelly_axion_1978,feng_dynamical_2020, barducci_updated_2023,benato_invisible_2019, dent_pathfinder_2022}. This cancellation is expected to be exact in the case of dark photons (which couple similarly to the SM $\gamma$), but may only hold approximately for the scalar and ALP cases. Corrections due to nuclear structure dependent terms are neglected here~\cite{donnelly_axion_1978, krcmar_search_2001}, so limits on the couplings may carry additional model dependence if these corrections are non-negligible.
Under the approximation that the NME cancels, the branching ratio, $\mathrm{BR_{inv}}$, is independent of the overall transition strength. The high multipolarity of the transitions considered below enters only through phase space suppression near the energy endpoint for the transition and order unity factors that depend on angular momentum. 

\subsection{Relative decay rates}
\label{sec:decay_rates}
For a given transition, the invisible branching ratio $\mathrm{BR_{inv}} = (\Gamma_\chi/\Gamma_\gamma)/(1+\alpha_{IC})$ for the case of $\Gamma_\chi \ll \Gamma_\gamma$ that is considered here. Here $\alpha_{IC}$ is the internal conversion coefficient of the transition, and $\Gamma_\chi/\Gamma_\gamma$ is the ratio of the transition rates for emission of a massive particle, $\chi$, relative to the transition rate for emission of a $\gamma$, $\Gamma_\gamma$. Under the assumption that the NMEs are common to leading order, the relative transition rate for the emission of a scalar $\phi$ with proton coupling $g_p$ and mass $m$ through an electric multipole transition with total angular momentum change $L$ (i.e., an ``E$L$'' transition) is:

\begin{table*}[t]
\caption{\label{tab:transitions} Transition rate ratios, $\Gamma_\chi/\Gamma_\gamma$, for the isotopes considered here. In each case, the transition ratio is given by the table entry multiplied by the coupling listed in the header (with the specific coupling varying for the scalar, dark photon, and ALP cases). The phase space factor listed in the table is written in terms of $\mu = m/E_\gamma$, and the numerical prefactor comes from evaluating Eqs.~\ref{eq:scalar_rate}--\ref{eq:alp_rate} for a given transition and decay channel. The excited state half-life ($T_{1/2}$), recoil energy of the daughter nucleus for $\gamma$ emission ($E_R$), and the fraction of parent decays that yield an isolated delayed recoil peak ($f$) are also indicated. Transitions that are prohibited at leading order by angular momentum or parity selection rules are indicated by a dash.}
\begin{ruledtabular}
\begin{tabular}{lcccccccccc}
 & Excited & $E_\gamma$ & & & $E_R$ & & \multicolumn{3}{c}{$\Gamma_\chi/\Gamma_\gamma$}  \\[2pt] \cline{8-10}
\rule{0pt}{2.4ex}Parent & state & [keV] & Mult. & $T_{1/2}$ & [eV] & $f$ & \textit{scalar} $(\times g_p^{2})$ & \textit{dark photon} $(\times \epsilon^{2})$ & \textit{ALP} ($\times$ $[\mathrm{GeV}^2]/f_{aN}^{2}$) \\[1pt]
\hline
\rule{0pt}{2.4ex}
$^{7}$Be   & $^{7}$Li$^{*}$          & 477.6  & M1 & 73 fs    & 17.5 & --   & -- & $(1-\mu^2)^{3/2}$ & $3.7\,(1-\mu^2)^{3/2}$ \\
$^{88}$Zr  & $^{88\mathrm{m}}$Y      & 392.9  & E3 & 0.30 ms  & 0.94 & 0.97 & $8.2\,(1-\mu^2)^{7/2}$ & $(1-\mu^2)^{5/2}\,[1+\tfrac{3}{4}\mu^2]$ & -- \\
$^{90}$Nb  & $^{90\mathrm{m}}$Zr     & 2319.0 & E5 & 0.81 s   & 32.1 & 0.82 & $9.1\,(1-\mu^2)^{11/2}$ & $(1-\mu^2)^{9/2}\,[1+\tfrac{5}{6}\mu^2]$ & -- \\
$^{137}$Cs & $^{137\mathrm{m}}$Ba    & 661.7  & M4 & 2.55 min & 1.72 & 0.85 & -- & $(1-\mu^2)^{9/2}$ & $8.4\,(1-\mu^2)^{9/2}$ \\
$^{207}$Bi & $^{207\mathrm{m}}$Pb    & 1063.7 & M4 & 0.81 s   & 3.77 & 0.73 & -- & $(1-\mu^2)^{9/2}$ & $8.4\,(1-\mu^2)^{9/2}$ \\
\end{tabular}
\end{ruledtabular}
\end{table*}

\begin{equation}
\label{eq:scalar_rate}
\frac{\Gamma_\phi}{\Gamma_\gamma} = \frac{g_p^2}{e^2}\frac{L}{L+1}\,\left(1-\left[\frac{m}{E_\gamma}\right]^2\right)^{L+1/2}
\end{equation}
Here and elsewhere natural units are used with $e^2 = 4\pi\alpha$, where $\alpha$ is the fine structure constant. For $L=1$, this relative transition rate was previously given in~\cite{barducci_updated_2023}, while for $L=2$, this result is larger by a factor of 4/3 than the estimate used in Refs.~\cite{benato_invisible_2019, dent_pathfinder_2022}.
For emission of a dark photon, $A'$, with coupling $\epsilon$, the relative rates in a magnetic multipole transition M$L$ and in an E$L$ transition are:
\begin{eqnarray}
\left(\frac{\Gamma_{A'}}{\Gamma_\gamma}\right)_{\mathrm{M}L} &=& \epsilon^2\,\left(1-\left[\frac{m}{E_\gamma}\right]^2\right)^{L+1/2}, \nonumber \\
\left(\frac{\Gamma_{A'}}{\Gamma_\gamma}\right)_{\mathrm{E}L} &=& \left(\frac{\Gamma_{A'}}{\Gamma_\gamma}\right)_{\mathrm{M}L} \frac{1+\frac{L}{L+1}\left(\frac{m}{E_\gamma}\right)^2}{1-\left(\frac{m}{E_\gamma}\right)^2},
\end{eqnarray}
where the E$L$ transitions contain an additional term from the longitudinal polarization of the $A'$, which is not present for M$L$ transitions. For $L=1$, these rates were also given in Refs.~\cite{feng_dynamical_2020, lou_probing_2026}, while the $L=2$ expression differs from Ref.~\cite{dent_pathfinder_2022} through the inclusion of the longitudinal contribution.
For emission of an ALP, $a$, the relative rate is:
\begin{equation}
\label{eq:alp_rate}
\frac{\Gamma_a}{\Gamma_\gamma} = \frac{16}{e^2}\,\frac{L}{L+1}\,\frac{m_N^2}{\tilde{g}^2 f_{aN}^2}\,\left(1-\left[\frac{m}{E_\gamma}\right]^2\right)^{L+1/2},
\end{equation}
for an M$L$ transition~\cite{donnelly_axion_1978, PhysRevD.75.052004}, where $m_N$ is the nucleon mass, $f_{aN}$ is the ALP–nucleon decay constant defined as in~\cite{dent_pathfinder_2022}, and $\tilde{g} = g_s - 2g_l/(L+1)$ is the effective $g$-factor of the nucleon undergoing a spin-flip transition with total change in angular momentum $\Delta j = L$, in terms of its spin and orbital $g$-factors~\cite{bohr_mottelson_1969}. For the transitions considered here in which the unpaired nucleon is a neutron ($^{137}$Ba and $^{207}$Pb), we assume $g_l = 0$ and $\tilde{g} = g_n = -3.83$~\cite{navas_review_2024}. For the M1 transition of $^7$Li, the unpaired nucleon is instead a proton, and we assume $g_s = 5.59$ and $g_l=1$ giving $\tilde{g} = 4.59$ from the expression above. For $L=1$, this expression reduces to the standard expression in prior literature~\cite{donnelly_axion_1978, haxton_red_1991, avignone_search_1988,krcmar_search_2001, belli_search_2012}.

\subsection{Sensitivity projections}

For scalars, we consider $^{88}$Zr ($T_{1/2} = 83.4$~d, available from the National Isotope Development Center), which populates the $E=392.9$~keV isomer of $^{88}$Y ($T_{1/2} = 0.30$~ms). This isomeric state provides a single delayed E3 transition, producing a recoil energy $E_R = E_\gamma^2/2M = 0.94$~eV. While below the energy threshold of the STJs used in the current phase of the BeEST experiment, recoils at this energy are well-matched to arrays of microwave kinetic inductance detectors (MKIDs), for which multi-kilopixel arrays with energy resolution as low as $\sigma_E \approx 40$~meV have been demonstrated for single optical photons (with comparable deposited energy as $E_R$ above)~\cite{walter_mkid_2020, zobrist_membraneless_2022}. Single STJs at this resolution have also been demonstrated previously~\cite{martin_resolution_2006}, although further work is required to extend those to large arrays. Kinetic inductance detectors with $\sigma_E \approx 17$~meV have also been demonstrated for single far-infrared photons at lower energies~\cite{day_25micron_2024}. Alternative techniques using arrays of transition edge sensors (TESs) may also provide sufficient energy resolution~\cite{lita_counting_2008}. The second isotope considered here, $^{90}$Nb ($T_{1/2} = 14.6$~h), populates the 2319~keV isomeric state of $^{90}$Zr, which decays via an E5 transition and produces a larger $E_R = 32$~eV, which is well matched to the resolution of the STJ sensors already demonstrated in BeEST.  $^{90}$Nb is relatively unique due to the high energy of the $^{90\mathrm{m}}$Zr isomeric transition, which enables masses as high as $m_\phi \approx 2.3$~MeV to be probed. The relatively short half life of  14.6~h would likely require implantation into the STJs using the same beamline where the $^{90}$Nb is produced, following techniques developed by the SALER experiment~\cite{leach_superconducting_2022, templet_next_2026, saler_inprep_2026}.

For the ALP searches, we consider two alternative isotopes with isomeric M4 transitions. The first isotope, $^{137}$Cs ($T_{1/2} = 30.1$~y), populates the 661.7~keV isomeric state of $^{137}$Ba ($T_{1/2} = 2.55$~min), whose M4 transition has previously been used in axion searches~\cite{Zehnder1981Ba137, PhysRevD.75.052004}, providing a recoil with $E_R = 1.7$~eV. The second isotope, $^{207}$Bi ($T_{1/2} = 31.6$~y), decays by electron capture to populate the isomeric state of $^{207}$Pb at 1633~keV ($T_{1/2} = 0.81$~s), which de-excites through a 1063.7~keV M4 transition followed promptly by a 569.7~keV E2 transition. Although this isomeric state decays through multiple transitions, since the intermediate state lifetime (130~ps) is much longer than the time for the recoiling nucleus to stop after the first decay (see, e.g., Ref.~\cite{bray_high-precision_2024}), the two recoil energies will sum together without additional broadening, giving a recoil energy peak at a total energy of 3.8~eV. While other candidates also exist, we focus on these examples because the longer-lived isotopes are commercially available. $^{90}$Nb is considered due to its uniquely high $\gamma$ energy for an isomeric transition, although as noted above would require on-line production.

\begin{figure*}[t]
    \centering
    \includegraphics[width=\textwidth]{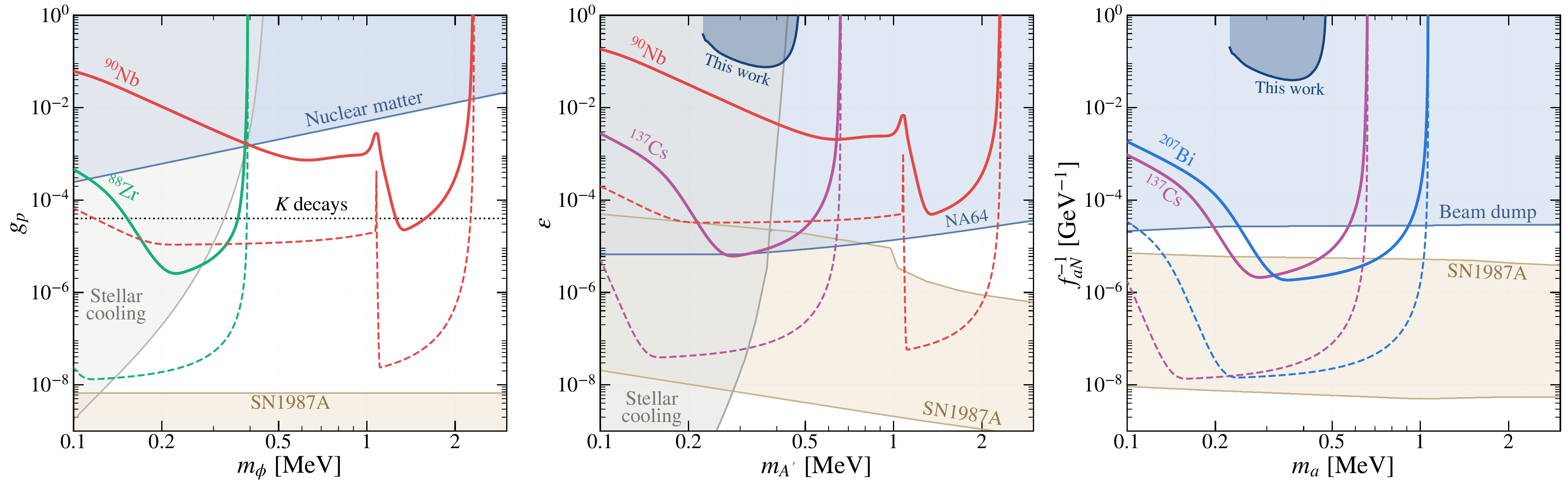}
    \caption{Projected statistical sensitivity (90\% CL) for the isotopes described in the text for scalars (left), dark photons (center), and ALPs (right). Projections are shown for $^{88}$Zr (green), $^{90}$Nb (red), $^{137}$Cs (magenta), and $^{207}$Bi (blue). The solid lines show nearer term projections under the assumptions described in the text, while the dashed lines show more ambitious future projections with improved energy resolution and a larger number of decays. Dark blue regions (center and right panels) show the 90\% CL upper limits from this work based on the branching ratio limits from Fig.~\ref{fig:brlimit}. For the scalar (left), limits from binding in nuclear matter are shown in the light blue region~\cite{liu_electrophobic_2016}, while the light blue region on the dark photon plot corresponds to limits from NA64~\cite{banerjee_dark_2019}, and on the ALP plot to limits from beam dump experiments~\cite{dent_pathfinder_2022}. Model dependent limits from kaon decays are indicated by the black dotted line in the scalar plot~\cite{dent_pathfinder_2022}. Regions excluded by
    stellar cooling~\cite{noauthor_stars_1996, hardy_stellar_2017} (light gray) and by SN1987A (light brown)~\cite{chang_supernova_2018, chang_revisiting_2017} are also shown~\cite{dent_pathfinder_2022}.}
    \label{fig:statreach}
\end{figure*}

Since dark photons follow the same selection rules as $\gamma$s, any of the isotopes considered above can be potentially sensitive. For conciseness, we calculate the projected sensitivity for $^{137}$Cs and $^{90}$Nb in Figure~\ref{fig:statreach}, but this calculation could also be extended to other isotopes. Table~\ref{tab:transitions} summarizes the expected transition rate ratios for all of the isotopes that feed the long-lived isomeric states considered here.

Figure~\ref{fig:statreach} shows the projected statistical sensitivity of these isotopes to scalars, dark photons, and ALPs coupled to nucleons~\cite{dent_pathfinder_2022}.
The observed limits from this work (see Sec.~\ref{sec:results}), converted from the branching ratio shown in Fig.~\ref{fig:brlimit} to the coupling using the relative decay rates from Sec.~\ref{sec:decay_rates}, are shown in dark blue for comparison. For the scalar, previous constraints arise from the effect of such a new particle on the binding energy of nuclear matter~\cite{liu_electrophobic_2016, dent_pathfinder_2022}. For the dark photon and ALP, the strongest laboratory bounds come from the NA64 and beam dump experiments, respectively~\cite{dent_pathfinder_2022}. Astrophysical constraints from stellar cooling and SN1987A provide stronger constraints in certain regions of parameter space for all three decay channels~\cite{dent_pathfinder_2022}.

For each isotope, two scenarios are shown in the projected sensitivities in Fig.~\ref{fig:statreach}. The nearer term (solid) curves assume one month of integration time using device parameters consistent with properties that have been demonstrated in previous work. For $^{90}$Nb, we assume a 32-pixel STJ array with $\sigma = 0.64$~eV resolution (1.5~eV FWHM~\cite{kim_signal_2025}), while for $^{88}$Zr, $^{137}$Cs, and $^{207}$Bi, a 1000-pixel array with $\sigma = 40$~meV resolution is assumed. The assumptions for the STJ array are consistent with the BeEST Phase-III detector~\cite{kim_signal_2025}. For the 1000-pixel array, optical arrays as large as 20k pixels of MKIDs with similar energy resolution have been previously demonstrated for astronomical imaging arrays~\cite{walter_mkid_2020, szypryt_large-format_2017}, while individual high-resolution STJs have also been demonstrated at this resolution~\cite{martin_resolution_2006}. Arrays of STJs with up to 128~pixels have been fabricated~\cite{templet_next_2026}, but not with this energy resolution. Reaching 1000-pixel STJ arrays at these resolutions would thus require further development, but would provide a potential parallel path to MKID-based arrays. The decay rate per pixel is assumed to be 200~Hz for all isotopes. For all projections, we assume a live time fraction of 70\% of the integration time.

In addition, longer term projections are shown based on potential future scaling of the array sizes and energy resolution beyond currently demonstrated parameters (dashed). These longer term projections assume a 100~kilopixel MKID array for all isotopes, operated at a decay rate of 2~kHz per pixel for one year. While this provides an ambitious future target, the array size is still an order of magnitude smaller than the megapixel scale arrays under development for future astronomical applications~\cite{mazin_optical_2019, smith_mkidgen3_2024}. The energy resolution for these more ambitious projections is assumed to reach the statistical limit for an Al resonator read out with a quantum limited parametric amplifier~\cite{zobrist_wide-band_2019}. Under this assumption, for a pair-breaking detector such as an MKID, we assume a resolution limit $\sigma_E = \sqrt{F \epsilon E}$, where $F \approx 0.2$ is the Fano factor for the quasiparticle downconversion cascade and $\epsilon \approx 0.31$~meV is the mean energy required to create a quasiparticle in Al~\cite{kurakado_possibility_1982, kozorezov_quasiparticle-phonon_2000}.

The Fano limited resolution above would correspond to $\sigma_E = 8.5$--$50$~meV at the recoil energies considered here, which exceed the resolutions demonstrated to date at the relevant energies, although resolutions within a factor of $\sim$2.5 of this limit have been demonstrated for optical photons in MKIDs using phonon-trapping layers that suppress the escape of athermal phonons into the substrate~\cite{zobrist_membraneless_2022}. However, the improved sensitivity for these longer term projections is primarily driven by the increased number of decays, and significant sensitivity improvements would still be possible even without these further improvements in detector resolution through scaling the arrays at existing energy resolutions to large sizes.

In addition, for the longer-lived isotopes considered here (i.e., $^{137}$Cs and $^{207}$Bi), reaching the $>$kHz decay rate per sensor requires higher implanted doses than for shorter lived isotopes such as $^{90}$Nb. Achieving the required doses without degrading the energy resolution of the device remains to be demonstrated. Previous work has demonstrated successful implantation of magnetic Mn impurities into Al MKIDs at doses up to $5\times 10^{14}$ ions/cm$^2$, without degradation of the MKID quality factors after annealing~\cite{moore_quasiparticle_2009}. The assumed activities here would require roughly an order of magnitude larger ion implantation doses (albeit with non-magnetic impurities), assuming this dose level were to be implanted into existing MKID designs. The projected activities could either be achieved with larger implantation doses or larger area MKIDs at the previously demonstrated dose levels.

Finally, these projections typically assume that the delayed transition provided by the isomeric state allows backgrounds from the initial decay to be fully separated from the subsequent de-excitations. For sources such as $^{137}$Cs where a $\beta$ decay feeds the isomeric state, the $\beta$ itself can typically be vetoed since it deposits energy well above the energies of interest for the nuclear recoils when passing through the sensor or substrate. However, it is possible that a rare population of decays could deposit only eV scale energies in the sensor, potentially evading the vetoing. If required, an additional anti-coincidence detector could be placed above the implanted sensors to further veto such rare backgrounds. Similar techniques have been previously used to reject surface events in cryogenic detectors for dark matter searches~\cite{PhysRevD.111.012006}. The energy resolutions assumed above have also only been demonstrated for the absorption of optical photons. The response of these sensors to nuclear recoils at $\sim$eV scale energies has not yet been demonstrated.


\section{\label{sec:concl}Conclusions}
This work presents a search for invisible decay modes in the de-excitation of the $^7$Li excited state produced following the electron capture decay of $^7$Be through a precision analysis of the spectrum observed in the BeEST experiment. This search provides a direct limit on the branching ratio for such invisible decay modes of the 477.6~keV excited state of $^7$Li that is independent of the interaction model for a two-body decay, reaching at best $\mathrm{BR}_{\mathrm{inv}} < 1.0\times10^{-3}$ at 90\% CL for invisible particle masses near 420~keV. This limit on the branching ratio can also be interpreted as a limit on the coupling to various models for such invisible decay modes, such as models that could produce emission of dark photons or ALPs. While the corresponding constraints on these decay modes are not yet competitive with the most sensitive prior laboratory searches, the independent bounds from a direct search for these decay products in nuclear decays provide a complementary technique for constraining such models. 

While $^7$Be was chosen for the initial phases of the BeEST experiment since it is a well-optimized source to search for sterile neutrinos, the short half-life of the excited state of the $^7$Li daughter leads to backgrounds for the models considered here, and systematics in the knowledge of these background shapes limit the achievable sensitivity with this isotope, even if this proof-of-principle analysis were extended to the full BeEST Phase-III dataset. Future experiments using the same techniques as BeEST but employing isotopes with delayed isomeric transitions may substantially improve the sensitivity possible with these techniques. A number of candidate isotopes that are commercially available appear to provide isomeric states that are well-optimized for each decay mode considered here. 

Projected sensitivities using these more optimized isotopes indicate it may be possible to explore new parameter space for these invisible decay channels using current detector technologies implanted with such isotopes. Further scaling these techniques to even larger arrays of sensors with higher activity and improved energy resolution may allow such searches to probe several orders of magnitude beyond existing laboratory-based bounds for dark sector particles with couplings to nucleons, provided backgrounds remain sub-dominant for such isomeric transitions. Such techniques may allow precision nuclear recoil spectroscopy to provide new tools for searching for dark sector particles beyond the sensitivity of existing laboratory or astrophysical constraints. 


\begin{acknowledgments}
The BeEST experiment has been supported, in part, by the U.S. Department of Energy, Office of Science, Office of Nuclear Physics (Award Nos. DE-SC0021245 and SCW1758); the Gordon and Betty Moore Foundation (Grant No. 10.37807/GBMF11571); the Natural Sciences and Engineering Research Council of Canada (NSERC); and the European Metrology Programme for Innovation and Research (EMPIR), through the 20FUN04 PrimA-LTD Project. This research was undertaken, in part, with support from the Canada First Research Excellence Fund through the Arthur B. McDonald Canadian Astroparticle Physics Research Institute (McDonald Institute). Additional support was provided by the Fundação para a Ciência e a Tecnologia (FCT, Portugal), through project UID/04559/2020 (LIBPhys), and the French National Research Agency (Agence Nationale de la Recherche). This work has received support from the French government, managed by the National Research Agency (ANR), under the France 2030 program as part of the CaeSAR project, reference "ANR-23-EXES-0001”, and the Normandy Region. TRIUMF receives federal funding through a contribution agreement with the National Research Council of Canada. This work was supported by the Lawrence Livermore National Laboratory (LLNL) Laboratory Directed Research and Development (LDRD) Program under Project No. 26-ERD-008. This work was performed under the auspices of the U.S. Department of Energy by LLNL under Contract No. DE-AC52-07NA27344. This work was supported in part by the U.S. Department of Energy, Office of Science, Office of Nuclear Physics under award DE-SC0012654.\\
\\
{\em AI usage statement:} We used AI tools during this research. Claude Code (models Opus 5.5 and Opus 4.8) was used to aid in the development of custom analysis and simulation code developed for this work. Opus 5.5 and Fable 5.1 were used to review the calculations and manuscript for errors and to ensure the written manuscript was consistent with the code implementation. The authors reviewed all code and comments produced by these AI tools by hand and are fully responsible for the accuracy of all statements in the manuscript.
\end{acknowledgments}



\bibliographystyle{apsrev4-2}
\bibliography{invisibleref}

\end{document}